# Content and context in a computational model of cortical hierarchy

**Vasily Morzhakov**

December 29, 2026

## Abstract

How can cortical areas with a similar internal organisation perform such different computations?

We develop a model in which a cortical area consists of minicolumns that describe the same range of patterns in different contexts. Recognition determines both what is present and the context in which it occurs. Prediction determines how the same content would appear in another context.

We extend this model from a single area to a hierarchy of areas. Each active minicolumn transmits its content through connections determined by its context. The contributions of all active minicolumns are added together. The resulting signal can be interpreted by another area operating on the same principle, with its own system of contexts. What served as a context in one area can thus become part of the pattern to be explained in the next.

We demonstrate this on two synthetic tasks. In one, the position of a human figure provides a context for recognising the body and subsequently contributes to determining the viewpoint of the camera. In the other, the positions and appearances of individual faces of a cube jointly determine its spatial orientation. Exchanging the appearances of two faces while preserving their positions increases the median error in orientation from 1.8 to 24.6 degrees.

These experiments suggest a computational principle by which successive cortical areas could form representations of increasingly complex properties of the world while retaining the same organisation.

## 1. Introduction

What do the minicolumns of a cortical area have in common, and in what respect does one differ from another? Consider an area concerned with faces. One possibility is that different minicolumns specialise in different people. Another is that every minicolumn can describe any of the people, and each specialises in a different orientation of the face.

In the second case two people seen in profile may activate the same minicolumn. Their descriptions within it must differ. Conversely, two views of one person may activate different minicolumns. We would like the description formed in one of them to be intelligible to the other. A description obtained in profile can then be used to predict a frontal view.

The distinction applies equally well to a hypothetical auditory area. Suppose that its minicolumns specialise in the fundamental frequency of a sustained note. Two instruments playing the same note would have to be distinguished by their contents. The content obtained for one instrument could then be used to predict how it would sound at a different frequency. This is a proposed use of the model. The experiments here concern vision.

Our starting point is a set of autoencoders with a shared latent space [1], which describes one area of this kind. The present paper adds what happens between areas. The output of an area is a set of active minicolumns with their contents. If this output can serve as the input of a second area built in the same way, the second area can find something that the first one did not represent, and its own output can be passed on again. Figure 1 shows this step. It consists of transport into a zone, the zone with its own function, and transport out of it.

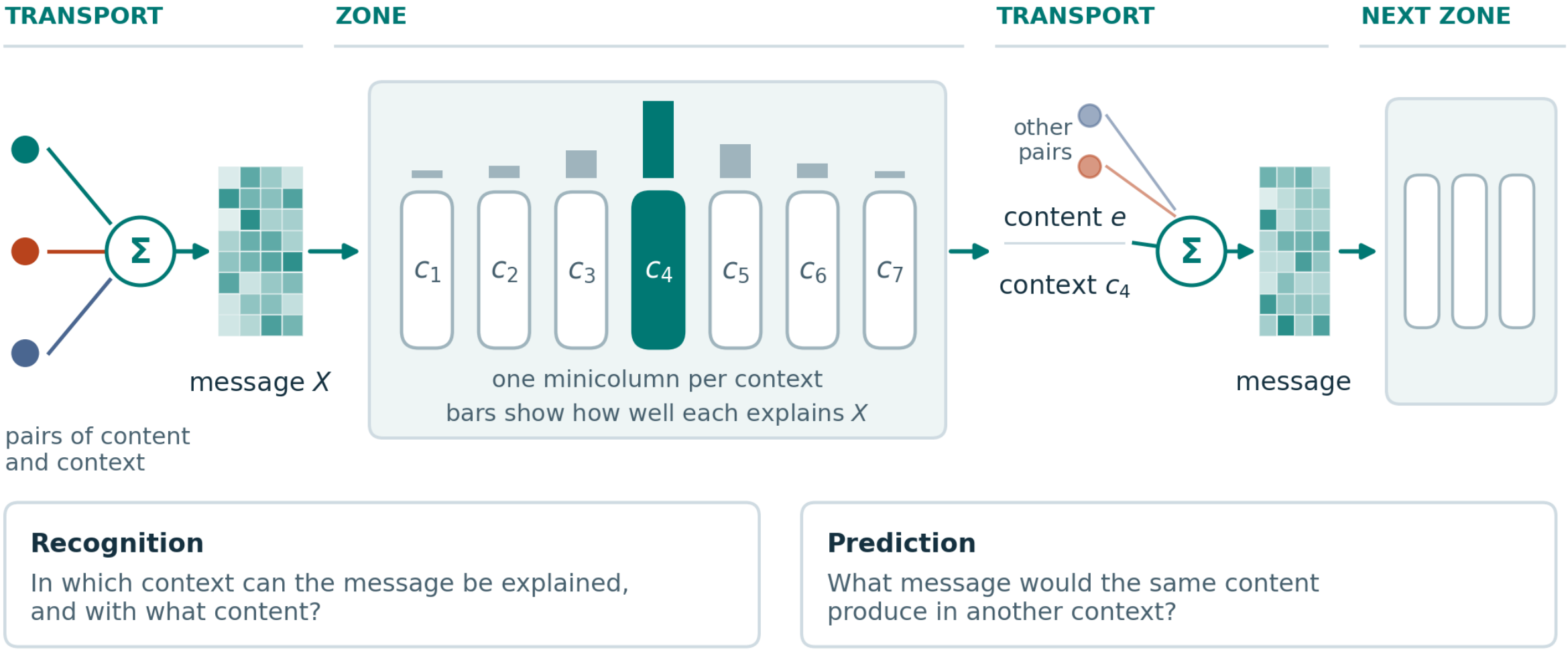

*Figure 1. One step of a chain.* Pairs of content and context are added into a message. Every minicolumn of the zone tries to explain the message in its own context. The best explanation gives a new pair, which is sent on in the same way. The shades in the messages are schematic.

This step can be repeated if three conditions hold. The minicolumns of a zone must use a common content (Section 3). The message must preserve which content occurred in which context (Section 4). A zone must be able to do its work directly on a message (Section 5).

## 2. A zone

We call a population organised in this way a *zone*. The index $c$ of a minicolumn specifies the context it represents. All minicolumns of a zone are indexed by the same variable or set of variables. It might be an orientation in one zone and a frequency in another.

Let $X$ be the input to the zone. Each minicolumn has an encoder $g_c$, which forms a candidate content $\mathbf{e}_c$, and a decoder $f_c$, which predicts the contribution $U_c$ that a pattern with this content would make to the input.

$$\mathbf{e}_c = g_c(X), \qquad U_c = f_c(\mathbf{e}_c)$$

**Recognition.** The zone does not know the context in advance. It compares how well the minicolumns explain the input. We measure the support for a candidate by how much its contribution reduces the squared residual.

$$s(c) = \|X\|^2 - \|X - U_c\|^2 = 2\langle X, U_c \rangle - \|U_c\|^2$$

A candidate gains support where its prediction coincides with the input and pays a penalty wherever it predicts activity. If one pattern is expected, the zone selects the strongest response. If several patterns can occur together, it keeps several separated maxima. The state of the zone is the set of active pairs.

$$S = \{(\mathbf{e}_1, c_1), \ldots, (\mathbf{e}_k, c_k)\}$$

**Prediction.** Once a pair has been found, we can specify another context $d$ and ask what the same content would produce there.

$$\widehat{X}_d = f_d(g_c(X))$$

Here the new context is a condition of the question. Asking for a frontal view does not tell the zone whose face to produce. That information has to come from the content formed during recognition. The effect of a change of context need not be known in advance. Turning a face changes which parts of it are visible, and the zone has to learn this from observations.

## 3. A common content

Suppose that one minicolumn interchanges two coordinates of its content and that its decoder reverses the interchange. Its reconstructions and its support for any input remain the same. Another minicolumn that receives this content will nevertheless misinterpret both coordinates. The coordinates of a collection of local models have to be aligned [2].

Paired training [1] aligns them. The zone sees the same pattern in two contexts. Each decoder must reproduce its own observation from the content of its own encoder and also from the content of the other encoder. The second task fails if the two minicolumns use their coordinates differently.

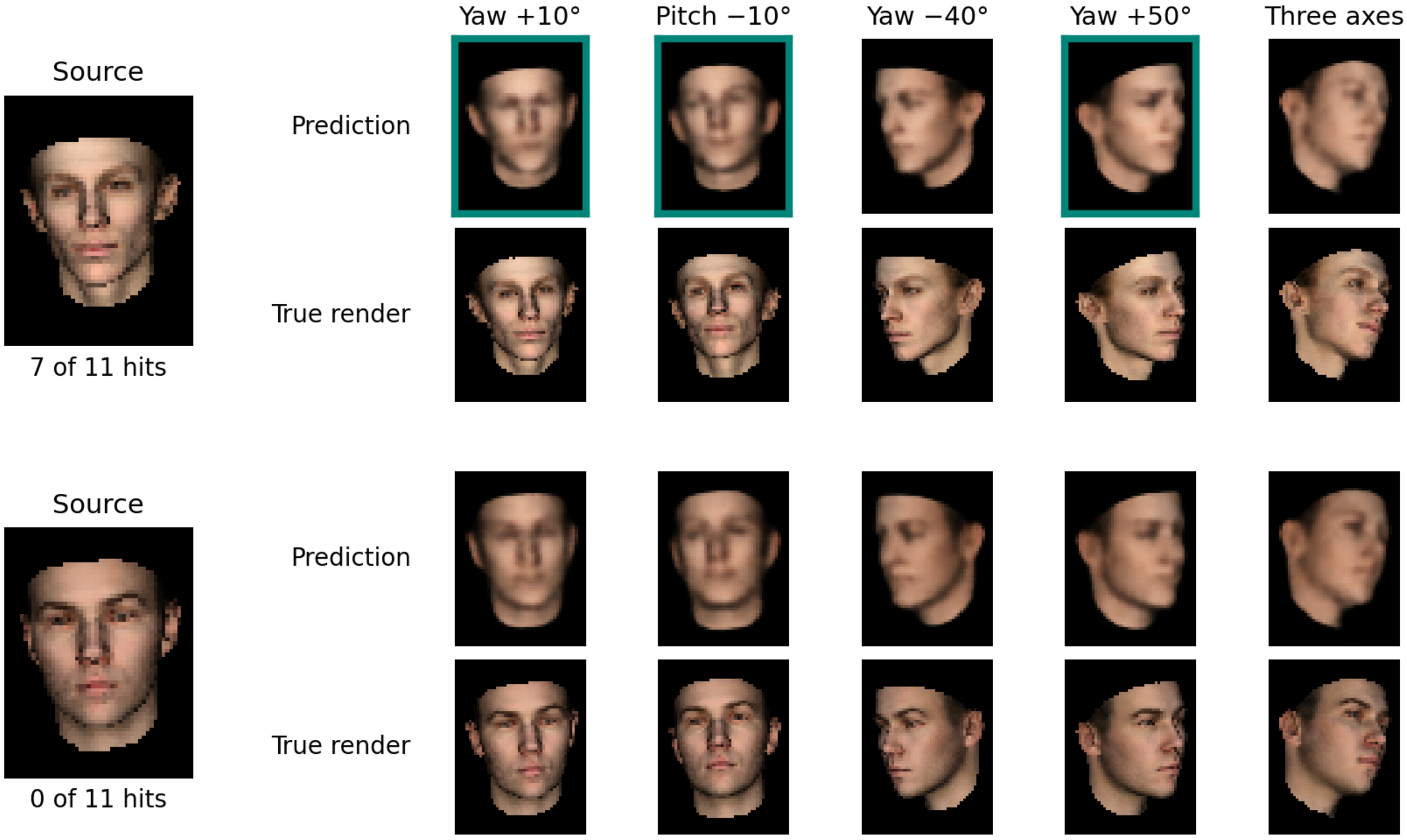

*Figure 2. A test of common content.* Each prediction starts from one view of a new person. A green frame indicates that the prediction was closer to the right person than to 99 others at the same orientation. The upper person has the median number of correct matches over 11 orientations, the lower person the smallest number. The examples come from the first of five training runs.

A decoder can produce a plausible face at the right angle and still lose the identity of the person. We therefore compare each prediction with 100 people at that angle. The test used 1,000 new people and 360 orientations. A zone with separate weights for every orientation, trained only to reproduce its own observations, matched 1.13% of the predictions to the right person, where chance is 1%. Paired training raised this to 17.02%. When the weights were smooth functions of the orientation, so that all orientations learned together, the result was 46.98%. A single autoencoder that receives the orientation as an additional input reached 47.58%. Both ways of sharing parameters across views improved on separate weights. The correspondence between the angles and their positions on the context map also mattered for transfer to unseen views (Appendix A).

The smooth zone can also find the orientation of the first view by itself. It chose the right one of 360 orientations for 77.33% of the images and then matched 40.44% of the predictions to the right person.

## 4. From one zone to the next

Which minicolumns of an area are active is only a part of its state. In the two-level cube example of [1] the upper level received a map of context likelihoods. This allowed it to ignore the markings on the cube. A map of contexts is insufficient if the next zone needs to know what was found there.

Consider two observations. In one, Anna is seen in profile and Boris from the front. In the other, Boris is seen in profile and Anna from the front. The same two orientation minicolumns are active in both observations, and the same two people are present. What has changed is the association of each person with an orientation. If the first zone sends only its active contexts, the two observations coincide. If it sends only a set of contents that do not depend on the view, they also coincide. Sending both sets separately does not help. The next zone needs to know **which content occurred in which context**.

A minicolumn has access to its own content, and its context is already specified by its place in the zone. Let $W(c)$ be the connections from minicolumn $c$ to the channels of the next zone. The contributions of the active minicolumns add up to the message $Y$.

$$Y = \sum_i W(c_i)\,\mathbf{e}_i$$

We call this operation *transport*. Each minicolumn uses the same connections whichever others are active, and the order of the contributions does not matter. Exchanging the two contents in the example changes the message by

$$Y - Y_{\text{exchanged}} = [W(c_1) - W(c_2)](\mathbf{e}_1 - \mathbf{e}_2).$$

If this difference vanishes, no later calculation can restore the distinction. If it is large enough, the next zone can learn what the distinction means for its own task.

The sum is a hypothesis about how zones can be connected when every minicolumn sends on its own. It is not the most accurate code for the reader. A zone that received the same pairs as an ordered list, with the same description of position, matched 3.8 percentage points more people than a zone that received the sum (Appendix B). An ordered list requires each sender to know its place among the active ones.

## 5. A zone that reads messages

Nothing in Section 2 requires the input $X$ to be an image. It can be a message. A zone that receives one compares how well its minicolumns explain it, and it predicts what the message would be in another context. It has no need to redraw an image or to recover a list of the pairs that were sent.

The context of the second zone is new. No single pair in the message states it, and it becomes available because the zone considers the pairs together with what it has learned about them. The result is again a pair, which can be transported in the same way. We tested this in two chains (Figure 3).

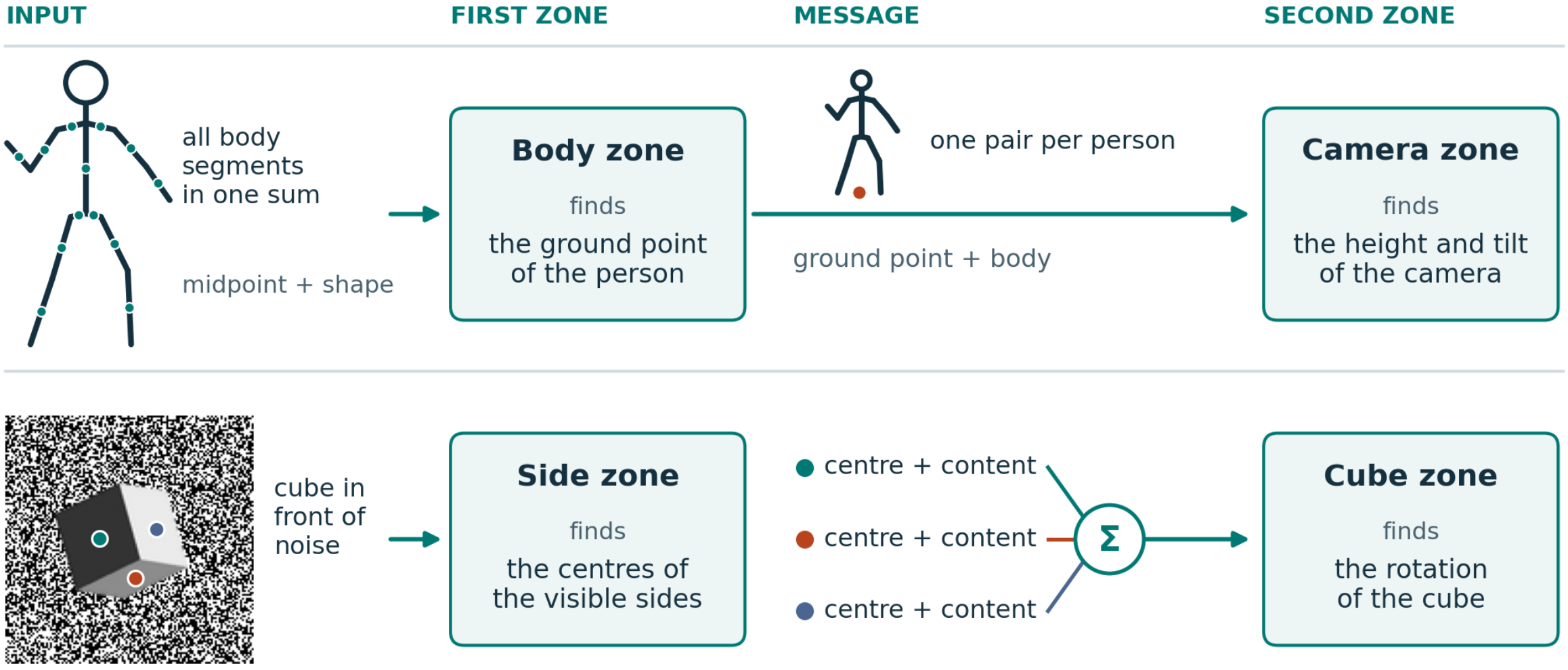

*Figure 3. Two chains.* In the upper chain both zones read messages. In the lower chain the first zone reads an image and the second reads the sum of three pairs. All zones have weights that are smooth functions of their context and were trained on pairs of observations.

## Body and camera

The body zone receives a sum over the segments of one person. Each segment contributes its length and orientation at its midpoint. The context of the zone is the image projection of the midpoint between the ankles, which we call the ground point. The zone finds this point in the message with a median error of 0.17 pixels, and its content describes the body. We first checked that the content is common to different positions. In a series of five training runs, a body zone predicted the message of the same person at positions that never occurred in training. It matched 83.0% of the predictions to the right person among 32, against 3.3% without paired training.

The body zone sends one pair, the ground point and the body. The context of the camera zone is the height and tilt of the camera. A single person leaves some freedom, since a higher camera can be traded for a different tilt. We add the support that a camera receives from the messages of all people in the scene. For one, two and three people the median error in height was 34.8, 27.0 and 22.2 cm. Always choosing the middle of the range gives 68.5 cm.

When the camera moves, a person standing still changes both shape and position in the image. The position selected a minicolumn in the body zone. In the camera zone it has become part of what must be predicted. We rendered each of 1,024 new people under two cameras. From the message under the first camera, the camera zone predicted the message under the second. We compared the prediction with the messages that the body zone actually sends for 32 people under the second camera. In two further tests the 32 candidates differed only in the body or only in the ground point.

| Prediction of the message under the second camera | Body and point differ | Body only | Point only |
| --- | ---: | ---: | ---: |
| Camera zone, first camera given | 1,012 | 986 | 949 |
| Camera zone, first camera found by the zone | 978 | 979 | 784 |
| First message repeated | 378 | 487 | 195 |

*Table 1. Correct matches in 1,024 cases.* The body zone found the ground point by itself in both images. The second camera was given. Random choice gives 32.

Repeating the first message shows how much can be achieved without a prediction. The description of the body hardly changes between the two cameras. Combined with the true new ground point, the old description would match 1,017 cases. The second column therefore shows that the camera zone preserves the description, and the third shows what it adds. It moves the person to where the second camera would see them.

The camera zone also uses the association between the two parts of a pair. In 2,422 scenes with two people we let them exchange their body descriptions while the two ground points stayed in place. The true arrangement received more support in 92.9% of the scenes. The median error in height was 27.2 cm for the true arrangement and 41.6 cm after the exchange.

## Sides and cube

In the first chain every message to the camera zone held one pair. The second chain tests whether the association survives when several pairs are added. The side zone receives an image of a cube in front of random black and white pixels. Its context is the centre of a side, and it finds the three visible sides. The cube zone receives the sum of the three pairs. Its context is the rotation of the cube about three axes, each within 20° of a base pose.

| | Rotation, median error | Prediction after another rotation, correct |
| --- | ---: | ---: |
| Cube zone, paired training | 1.80° | 84.1% |
| Cube zone, own observation only | 2.03° | 18.8% |
| Network trained on the true rotation | 1.40° | |
| Base pose, first message repeated | 18.3° | 16.8% |

*Table 2. Recognition and prediction by the cube zone.* Means over five training runs, 500 new cubes for recognition and 512 for prediction. Predictions are matched among 32 cubes, with both rotations given. If the zone finds the first rotation by itself, the paired zone reaches 81.8%.

During training the cube zone used the true rotation to select the encoder and decoder. At test time it estimated rotation by comparing reconstruction scores. For comparison, we trained a separate network to predict the rotation directly from the same message. The second row shows that good recognition does not guarantee a common content. Without paired training the zone still finds the rotation, but its predictions are hardly better than a repetition of the first message.

We then let two of the three sides exchange their contents. The sum still holds the same three contents and the same three centres. The cube zone gave more support to the true sum for every cube in every run. The rotation that it found in the exchanged sum was wrong by 24.6°, which is worse than the base pose (Figure 4). The association between content and context has survived the addition of three pairs, and the cube zone depends on it.

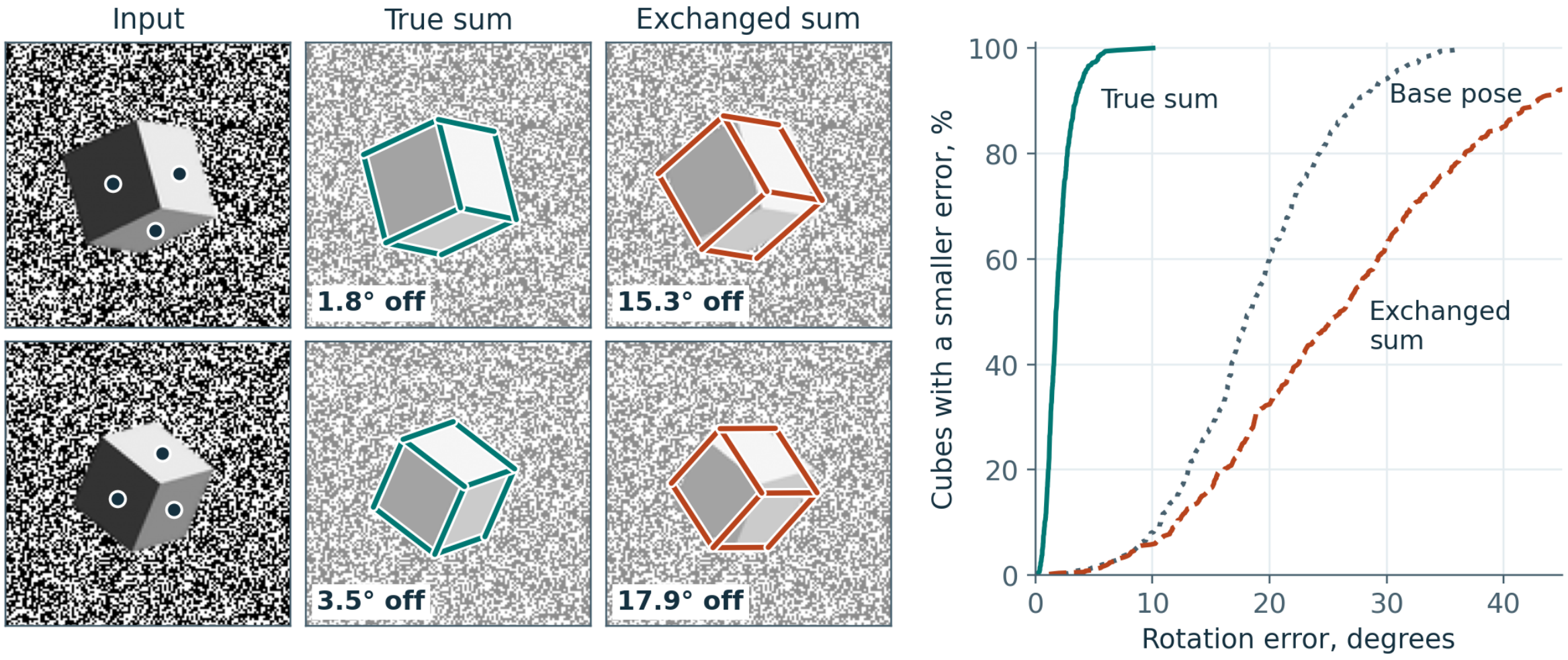

*Figure 4. The same contents and positions, associated differently.* The points are the centres found by the side zone. The outlines show the rotation found by the cube zone, drawn with the true size and position of the cube. The two cubes have the median and the 90th percentile of the error on the true sum. The curves show 500 cubes. Results of the first of five training runs.

## 6. Discussion

The experiments support one step that can be repeated. A zone takes a sum of pairs, finds a context that the pairs do not state, and returns a pair of the same kind. The body zone shows the full step, with a message on both sides. The camera zone and the cube zone show that such messages are sufficient for the next zone to recognise and to predict. The same construction served for a point on the ground, for the centre of a side, for a rotation and for a camera.

### Two roles of context

Within a zone, the minicolumn that reads a content specifies how to interpret it. Between zones, the minicolumn that sends a content specifies what it is associated with. A quantity can therefore change its role along a chain. The ground point is the context of the body zone and a part of the pattern for the camera zone. In [1] identity and orientation could exchange their roles between two models of one area. In a chain the exchange happens from one zone to the next.

An orientation, a fundamental frequency and the identity of a person have little in common as physical variables. Each can nevertheless specify which encoder and decoder are to be used. Weights that vary smoothly with the context require more, since neighbouring contexts must then be similar. Angles have a natural order. A list of names does not.

### Related models

If the context is a position and the only change is a translation, convolution already uses the same feature at different places, and group convolutions extend this to other specified symmetries [3]. The zones considered here learn the effect of a change of context from observations. Bilinear models separate two interacting factors, such as style and content [4], and conditional generative models receive the condition as an input [5]. A single zone belongs to this family. In capsule networks [6] the index of a capsule stands for a kind of entity and its vector describes the pose. A zone whose minicolumns specialise in orientation makes the opposite choice. Hawkins and colleagues [7] propose that a cortical column pairs a sensed feature with a location on an object. In the predictive coding model of Rao and Ballard [8] a higher area predicts the activity of a lower one and receives the error. The camera zone and the cube zone also predict the activity of another zone, but no error is sent in our experiments.

Binding by multiplication and combining by a sum are known from tensor product representations [9] and holographic reduced representations [10]. We use them to connect zones. The new element is a zone that takes such a sum as its input, performs its own inference on it and returns a pair that can be sent in the same form.

### Limits

Both chains contain two zones. We have not tested a third zone, nor how errors accumulate over a longer chain. The precision of the first zone already matters. An earlier cube chain with a less precise side zone gave an error of 8.7° (Appendix D).

Two patterns in the same context cannot be separated. If Anna and Boris are both seen in profile, their contents pass through the same connections and the message contains only their sum. The camera zone was trained with one person per message. For several people we sent separate messages and added the support. How a zone separates several patterns that share a context remains open.

All scenes are synthetic. The body segments were supplied by a generator, and the contexts and the pairs of observations were supplied during training. The body chain rests on one trained body zone and one trained camera zone. The cube chain rests on one side zone and five cube zones, for one kind of cube and a limited range of rotations. How a population acquires its specialisation is an open question. The functional role of cortical columns is still debated [11], and the interpretation of a minicolumn as an encoder and a decoder is a computational hypothesis.

## Appendix A. Common content in faces

The face models share a convolutional network and use a 16-dimensional content. In the first model each of the 360 orientations has its own bottleneck matrices. In the second each matrix is a combination of 27 learned matrices, with coefficients given by the constant and the first Fourier harmonic on each of three axes. We trained for 30 epochs on 40,000 pairs and tested on ten galleries of 100 new people by pixel mean squared error. Section 3 reports means over five training runs, with the orientation of the first view given unless stated otherwise.

With 10,000 pairs the Fourier model matched 22.50% and the model that receives the orientation as an input 26.06%. We also withheld a block of 27 neighbouring orientations from training. On these the Fourier model matched 45.87% and the model with the orientation as an input 49.44%. When the assignment of angles to the grid was permuted at random, the Fourier model fell to 1.64%. Learning from neighbours therefore requires that the order of the contexts is meaningful.

# Appendix B. Transport

We bind a content to its sender by an outer product [9] and combine the contributions by a sum [12]. For a coordinate $c$ on a grid axis of size $N$ let $\phi(c) = 2\pi(c + 1/2)/N - \pi$, applied along each axis. With fixed integer frequencies $\mathbf{k}_r$ for the channels and $\mathbf{b}_j$ for the content coordinates, the message is

$$Y_{rj} = \sum_i e_{ij} \exp\left(\mathrm{i}\,(\mathbf{k}_r + \mathbf{b}_j)^\top \phi(c_i)\right).$$

Here $e_{ij}$ is coordinate $j$ of the content of sender $i$. The next zone receives the real and imaginary parts. The components of $\mathbf{b}_j$ are drawn once from the range –2 to 2. In the comparison below, setting them to zero made no measurable difference.

We compared the sum with an ordered list of the visible body segments. Every zone predicted the same target, the sum of the visible segments at another position. Half of the training figures lacked one to eight segments. With whole figures at positions withheld from training, the zone matched 79.22% of the predictions among 32 people from the sum and 82.99% from the list with the same description of position. The difference is 3.77 percentage points (95% interval over five runs 2.33 to 5.21). The two inputs differ in size, 15,552 and 18,576 values, so the comparison does not isolate the effect of order.

# Appendix C. Body and camera

Each of up to 17 projected segments contributes a 96-dimensional code of its log length and undirected orientation at its midpoint. The body zone reads the sum as an 81 × 96 complex matrix in a magnified window around the person. It scans the window, selects the best context and refines it by 20 steps of gradient ascent on the support. The known position of the window converts the result to image coordinates. The error of the ground point was below 0.84 pixels for 95% of 2,048 images and above 2.4 pixels for 19. The content has 24 coordinates.

The camera zone receives a 4 × 24 complex matrix and has 12 content coordinates. The range of cameras is 1.2 to 4.0 m in height and 0° to 25° in tilt, scanned in steps of 0.1 m and 1°. It was trained on 100,000 episodes with three cameras each, on pairs taken at the true ground point, with the body zone frozen. The objective contains the reproduction of the own message, the prediction of the message under another camera and a penalty on the difference between the contents.

For Table 1 we used 32 panels of 32 new people. All were fully visible, one per scene, and each panel shared a change of camera. Predictions were compared with the candidates by cosine similarity. Candidates that differ in one part were built from the body descriptions and ground points of the panel, so some of them do not correspond to a possible view. Candidates are shared within a panel, and the 1,024 cases are not independent. When the ground point was given instead of found, the zone matched 1,014, 986 and 959 cases. A camera zone trained only to reproduce its own message matched 147, 103 and 103 of them.

The errors for one, two and three people come from 3,000 new episodes. The scenes with an exchange are those with exactly two fully visible people. Up to three of them come from one episode.

The series of five body zones in Section 5 used 12,000 training people and complete figures. The position of the person was given. A quarter of the grid of positions was withheld from training, each withheld position lying next to a used one.

# Appendix D. Sides and cube

The side zone is a set of autoencoders indexed by the position in a $128 \times 128$ image, with Fourier weights up to the eighth harmonic. It was trained on several views of the same side, with the outline of the side supplied as part of the target. At test it scans the image in steps of 4 pixels, keeps the three strongest maxima at least 12 pixels apart and refines them by gradient ascent on the support. The number of sides was given. In 45 of 1,000 images it missed a side by more than 4 pixels. A side sends 16 content coordinates, and the message is a $9 \times 16$ complex matrix.

The cube zone has 8 content coordinates and first-harmonic Fourier weights over three rotation angles. It was trained for 100 epochs on 20,000 cubes, each under two rotations, with the same objective as the camera zone. In training the search of the side zone started from the true centres. Validation cubes were used to choose this variant among five. Recognition uses a scan in steps of 5° and gradient ascent. The error is the angle of the rotation between the true and the found pose. Over the five runs it ranged from 1.77° to 1.84°, the prediction from 82.6% to 85.0% and the error after an exchange from 22.6° to 26.1°. A gallery for prediction consists of 32 cubes that share both rotations.

This is the second version of the chain. The first one used an earlier side zone, with separate weights for every position, and trained the cube zone on contents taken at the true centres. It gave an error of 8.7°. The earlier side zone had missed a side by more than 4 pixels in 86 of 500 images. We replaced it and repeated the test on new cubes.

# Code and experimental protocols

The source code is available at gitlab.com/Morzhakov/nm_2026. The experimental record at revision d6d6315a describes the training procedures, controls and evaluation protocols.

# Use of AI tools

The author used ChatGPT and Codex (OpenAI) and Claude (Anthropic) to discuss the theoretical model, design and run experiments, develop and review software, analyse results, prepare figures, and draft and revise the manuscript. The author takes full responsibility for the content of this work.

# References

[1] Morzhakov, V. (2018). Sets of autoencoders with shared latent spaces. arXiv:1811.02373. Sections 6–8 and 11.

[2] Roweis, S. T., Saul, L. K. & Hinton, G. E. (2001). Global coordination of local linear models. Advances in Neural Information Processing Systems 14.

[3] Cohen, T. & Welling, M. (2016). Group equivariant convolutional networks. Proceedings of the 33rd International Conference on Machine Learning, PMLR 48, 2990–2999.

[4] Tenenbaum, J. B. & Freeman, W. T. (2000). Separating style and content with bilinear models. Neural Computation 12(6), 1247–1283.

[5] Sohn, K., Lee, H. & Yan, X. (2015). Learning structured output representation using deep conditional generative models. Advances in Neural Information Processing Systems 28.

[6] Sabour, S., Frosst, N. & Hinton, G. E. (2017). Dynamic routing between capsules. Advances in Neural Information Processing Systems 30.

[7] Hawkins, J., Ahmad, S. & Cui, Y. (2017). A theory of how columns in the neocortex enable learning the structure of the world. Frontiers in Neural Circuits 11, 81.

[8] Rao, R. P. N. & Ballard, D. H. (1999). Predictive coding in the visual cortex: a functional interpretation of some extra-classical receptive-field effects. Nature Neuroscience 2(1), 79–87.

[9] Smolensky, P. (1990). Tensor product variable binding and the representation of symbolic structures in connectionist systems. Artificial Intelligence 46, 159–216.

[10] Plate, T. A. (1995). Holographic reduced representations. IEEE Transactions on Neural Networks 6(3), 623–641.

[11] Horton, J. C. & Adams, D. L. (2005). The cortical column: a structure without a function. Philosophical Transactions of the Royal Society B 360(1456), 837–862.

[12] Zaheer, M., Kottur, S., Ravanbakhsh, S., Poczos, B., Salakhutdinov, R. & Smola, A. J. (2017). Deep Sets. Advances in Neural Information Processing Systems 30.